\documentclass[conference,letterpaper]{IEEEtran}

\usepackage[utf8]{inputenc} 
\usepackage[T1]{fontenc}
\usepackage{url}
\usepackage{ifthen}
\usepackage{cite}
\usepackage[cmex10]{amsmath} 

\usepackage{amssymb}
\newif\ifQADlinks
\QADlinkstrue
\ifQADlinks
  \usepackage[unicode,colorlinks=true,allcolors=blue,bookmarksnumbered=true]{hyperref}
  \hypersetup{pdftitle={Quadratic Approximate Degradability Is Universal Near the Identity},
    pdfauthor={Yen-Chi Lee and Min-Hsiu Hsieh}}
  \newcommand{\paperdoi}[1]{doi: \href{https://doi.org/#1}{\nolinkurl{#1}}}
  \newcommand{\paperarxiv}[1]{\href{https://arxiv.org/abs/#1}{arXiv:#1}}
\else
  \newcommand{\paperdoi}[1]{doi: \url{#1}}
  \newcommand{\paperarxiv}[1]{arXiv:#1}
\fi
\newcommand{\N}{\mathcal N}
\newcommand{\D}{\mathcal D}
\newcommand{\Dep}{\N^{\mathrm{dep}}}
\newcommand{\Rmap}{\mathcal R}
\newcommand{\id}{\mathrm{id}}
\newcommand{\Tr}{\operatorname{Tr}}
\newcommand{\dn}[1]{\lVert #1\rVert_{\diamond}}
\newcommand{\tn}[1]{\lVert #1\rVert_1}

\newcommand{\ket}[1]{\lvert #1\rangle}
\newcommand{\bra}[1]{\langle #1\rvert}
\newcommand{\W}{\mathsf W}
\newcommand{\Sp}{\mathsf S_p}
\newcommand{\cb}{\mathrm{cb}}
\newsavebox{\mainresultbox}
\newenvironment{mainresult}{%
  \par\addvspace{5pt}%
  \setlength{\fboxrule}{0.4pt}%
  \setlength{\fboxsep}{3.5pt}%
  \begin{lrbox}{\mainresultbox}%
  \begin{minipage}{\dimexpr\linewidth-2\fboxsep-2\fboxrule\relax}%
}{%
  \end{minipage}%
  \end{lrbox}%
  \noindent\fbox{\usebox{\mainresultbox}}\par\addvspace{5pt}%
}
\newtheorem{theorem}{Theorem}
\begin{document}
\title{Quadratic Approximate Degradability\\Is Universal Near the Identity}
\author{%
  \IEEEauthorblockN{Yen-Chi Lee}
  \IEEEauthorblockA{Department of Mathematics\\
                    National Central University\\
                    Taoyuan, Taiwan}
  \and
  \IEEEauthorblockN{Min-Hsiu Hsieh}
  \IEEEauthorblockA{Quantum Computing Research Center\\
                    Hon Hai Research Institute\\
                    Taipei, Taiwan}
}
\maketitle

\begin{abstract}
How accurately can a receiver reconstruct the environment output of a quantum channel near the identity?
For every finite-dimensional channel $\N:A\to A$
with $\varepsilon=\dn{\N-\id_A}$, we construct an approximate degrading map with diamond-norm error at most $6\varepsilon^2$, a bound independent of both the system dimension and the Kraus rank. Our construction uses a first-order correction to the noise Kraus operators and improves the exponent in the general bound of Leditzky, Leung, and Smith from $3/2$ to $2$.
For mixtures $\N_p=(1-p)\id+p\Phi$ with an arbitrary fixed channel $\Phi$, we derive an exact formula for the quadratic coefficient of the optimal reconstruction error as $p\downarrow0$. This coefficient depends only on the commutators of the Kraus operators of $\Phi$ and vanishes if and only if these operators commute pairwise. Taking $\Phi$ to be a reset channel shows that the exponent $2$ is optimal in every fixed dimension $d\ge2$. For every fixed $\Phi$, the same first-order correction attains the optimal quadratic coefficient when applied directly to the Kraus representation induced by the mixture.
\end{abstract}


\section{The Reconstruction Problem}
\label{sec:intro}
\subsection{Background}
One difficulty in computing quantum capacity is to determine how much can be gained by optimizing coherent information jointly over many channel uses. Bhalerao et al.~\cite{BLL} recently showed that, in each fixed dimension, this gain vanishes throughout a neighborhood of the identity channel.

A familiar sufficient condition for such a single-letter capacity formula is degradability~\cite{DS}, which means that the receiver can reconstruct the environment output exactly. Yet even arbitrarily weak noise can make exact reconstruction impossible. How accurately, then, can the receiver reconstruct the environment output when the channel is close to the identity?

Consider a quantum channel $\N:A\to B$ with a Stinespring isometry $V:A\to B\otimes E$. For an input state $\rho$, the receiver and the environment obtain the reduced states
\begin{equation}
 \N(\rho)=\Tr_E(V\rho V^\dagger),\quad
 \N^c(\rho)=\Tr_B(V\rho V^\dagger).\label{eq:outputs}
\end{equation}
The receiver has access only to $B$. Can the receiver reproduce the state of $E$ without knowing which input was sent?

For the identity channel, we may take $V\ket{\psi}=\ket{\psi}_B\otimes\ket{0}_E$. The environment always receives the same state, so the receiver can reproduce it exactly by preparing $\ket{0}$.

Even weak noise can make the environment output depend on the input. Consider the qubit phase-flip channel $\N_p(\rho)=(1-p)\rho+pZ\rho Z$, where $Z$ is the Pauli $Z$ operator. A Stinespring isometry maps $\ket{0}$ to $\ket{0}_B\ket{e_+}_E$ and $\ket{1}$ to $\ket{1}_B\ket{e_-}_E$, where
\begin{equation}
 \ket{e_\pm}=\sqrt{1-p}\,\ket{0}\pm\sqrt p\,\ket{1}.\label{eq:phasestates}
\end{equation}
The two environment states are distinct for $0<p<1$, although both approach $\ket{0}$ as $p\downarrow0$. For an arbitrary input $\rho$, tracing out $B$ gives
\begin{equation}
 \N_p^c(\rho)=\rho_{00}\ket{e_+}\bra{e_+}
                  +\rho_{11}\ket{e_-}\bra{e_-}.\label{eq:phaseenv}
\end{equation}
The phase flip preserves the diagonal entries of $\rho$. The receiver can therefore measure the output in the computational basis and prepare $\ket{e_+}$ or $\ket{e_-}$ according to the outcome. This single procedure reproduces the environment output for every input.

Thus input dependence alone does not preclude exact reconstruction. This leads to our central question. \emph{As a channel approaches the identity, how rapidly does the optimal environment reconstruction error vanish?}

\subsection{Problem Formulation}
We now specialize to channels $\N:A\to A$ on a finite-dimensional system. Let $\N^c:A\to E$ be a complementary channel. We seek a single completely positive trace-preserving (CPTP) map $\D:A\to E$ that simulates $\N^c$ from the receiver's output. The same map must work for every input, including inputs entangled with a reference system. Following~\cite{SSWR}, we define the approximate-degradability error by
\begin{equation}
 \eta(\N)=\inf_{\D:A\to E\ {\rm CPTP}}\dn{\N^c-\D\circ\N}.
 \label{eq:eta}
\end{equation}
The error in~\eqref{eq:eta} is independent of the choice of complement. By Stinespring uniqueness, any complement is a minimal one followed by $\mathcal V(Y)=JYJ^\dagger$ for an isometry $J$. For any state $\tau$ on the minimal environment, the channel
\begin{equation}
 \Rmap(Y)=J^\dagger YJ+\Tr[(I-JJ^\dagger)Y]\,\tau\label{eq:leftinverse}
\end{equation}
satisfies $\Rmap\circ\mathcal V=\id$. Write $\eta_{\min}$ and $\eta_E$ for the infima in~\eqref{eq:eta} with the minimal and enlarged environments, respectively. Postcomposing a candidate degrading map with $\mathcal V$ gives $\eta_E\le\eta_{\min}$ by contractivity of the diamond norm under channel composition. Postcomposing in the other direction with $\Rmap$ gives $\eta_{\min}\le\eta_E$. Thus the two infima agree.

\subsection{Prior Work and Main Contributions}
Let $\varepsilon=\dn{\N-\id_A}$. Leditzky, Leung, and Smith~\cite{LLS} proved the general bound $\eta(\N)\le2\varepsilon^{3/2}$, together with quadratic bounds for Pauli noise models, including qubit depolarizing noise. Lo, Lee, and Hsieh~\cite{LLH} obtained a quadratic bound for mixtures of the identity with a noise channel whose Kraus operators are eigenoperators of its adjoint with a common real eigenvalue. Does a quadratic bound hold in general?

We show that it does. For every finite-dimensional channel $\N:A\to A$, we have $\eta(\N)\le6\varepsilon^2$ (Theorem~\ref{thm:universal}). The proof corrects the column of noise Kraus operators to first order and requires no eigenoperator assumption.

If the constant may depend on the dimension $d$, can the exponent be improved, even for $d=2$? To rule this out in each fixed dimension $d\ge2$, it suffices to find one family in that dimension and a constant $c_d>0$ such that every degrading map incurs an error of at least $c_d\varepsilon^2$ for all sufficiently small $\varepsilon>0$. Theorem~\ref{thm:coef} determines the optimal quadratic coefficient for mixtures of the identity with an arbitrary fixed channel. Taking the noise channel to be a reset channel then proves that the exponent is optimal in each fixed dimension. Moreover, the first-order correction~\eqref{eq:construction} from the proof of Theorem~\ref{thm:universal} attains this coefficient when applied directly to the Kraus representation obtained from the mixture. No new selection of a principal Kraus operator is needed.

The reconstruction error $\eta$ can be used to bound the regularization gain $Q-Q^{(1)}$ in quantum capacity~\cite{SSWR,LLS}, where $Q^{(1)}$ is the optimized single-use coherent information. Bhalerao et al.~\cite[Thm.~2]{BLL} show that this gain vanishes when $Q^{(1)}$ is sufficiently close to $\log_2 d$, where $d$ is the input dimension. Mao and Fang~\cite[Thm.~1.1]{MF} obtain the same conclusion when the channel input can be recovered with sufficiently small error. Both sufficient conditions depend on $d$, whereas Theorem~\ref{thm:universal} bounds $\eta$ directly in terms of the diamond distance to the identity, uniformly over all finite dimensions and Kraus ranks.

When the regularization gain vanishes, must the reconstruction error vanish as well? Theorem~\ref{thm:coef} gives a quantitative counterexample. For qubit depolarizing noise with total Pauli error probability $p$, $Q=Q^{(1)}$ for all sufficiently small $p>0$, yet $\eta=\tfrac{16}{3}p^2+o(p^2)$ (Sec.~\ref{sec:example}). Since $\varepsilon=2p$ in this example, the exponent $2$ in Theorem~\ref{thm:universal} is optimal even among channels with zero regularization gain.

Appendix~\ref{sec:imp} extends the reconstruction bound to approximately correctable channels and derives bounds on private capacity.

\subsection{Notation and Conventions}
We use the full diamond norm
\begin{equation}
 \dn{\Lambda}=\sup_{R,\,X\ne0}
 \frac{\tn{(\Lambda\otimes\id_R)(X)}}{\tn{X}} ,\label{eq:diamond}
\end{equation}
over finite references $R$. For Hermiticity-preserving maps one may optimize over states, so~\eqref{eq:eta} uses the normalization of~\cite{SSWR,LLS}. Replacing both trace norms by operator norms gives the completely bounded norm. By duality, $\|\Lambda^\dagger\|_{\cb}=\dn{\Lambda}$. For a CP map $\Psi$, $\dn{\Psi}=\|\Psi^\dagger(I)\|$. For Kraus operators $K_i$ of $\N$,
\begin{equation}
 [\N^c(X)]_{ij}=\Tr(XK_j^\dagger K_i).
 \label{eq:complement}
\end{equation}
Write $S=\sum_i\ket i\otimes S_i$ for an operator column, so $\|S\|^2=\|\sum_i S_i^\dagger S_i\|$. Products $QS$ have entries $QS_i$, and linear maps act on columns entrywise.

\section{A dimension-independent quadratic bound}
\label{sec:universal}

\begin{mainresult}
\begin{theorem}\ifQADlinks\phantomsection\fi\label{thm:universal}
For every channel $\N:A\to A$ on a finite-dimensional system, with $\varepsilon=\dn{\N-\id}$,
\begin{equation}
 \eta(\N)\le 6\varepsilon^2,\qquad 0\le\varepsilon\le2 .
 \label{eq:universal}
\end{equation}
The constant is independent of dimension and Kraus rank.
\end{theorem}
\end{mainresult}

\emph{Proof overview.} For $\varepsilon\le1/4$, we choose a principal Kraus operator close to the identity up to an output unitary. The remaining Kraus operators form a column of norm $O(\sqrt{\varepsilon})$.
A first-order correction to this column cancels the potentially dominant $O(\varepsilon^{3/2})$ term in the off-diagonal blocks.
We bound the residual off-diagonal blocks by $O(\varepsilon^{5/2})$ and the diagonal blocks by $O(\varepsilon^2)$. A linear bound covers the remaining range.

\subsection{Selection of a principal Kraus operator}
\label{sec:gauge}
We give a short proof of the Kraus selection step in the worst-case entanglement fidelity characterization of Fung and Chau~\cite{FC}. Stinespring continuity~\cite{KSW} also yields a noise column of norm $O(\sqrt{\varepsilon})$. Here we keep the factor $1/2$ in~\eqref{eq:gauge}.

Assume $\varepsilon\le1/4$. Let $K_\alpha$ be the Kraus operators defining $\N^c$. For each state $\rho$ on $A$ let $v(\rho)_\alpha=\Tr(\rho K_\alpha)$. Take a purification $\ket\psi$ on $A\otimes R$ and put $\psi=\ket{\psi}\bra{\psi}$. Since $\bra\psi(K_\alpha\otimes I_R)\ket\psi=\Tr(\rho K_\alpha)$, projecting the output onto $\ket\psi$ gives
\begin{equation}
\begin{aligned}
 \|v(\rho)\|_2^2
 &=\bra{\psi}(\N\otimes\id_R)(\psi)\ket{\psi}\\
 &\ge 1-\tfrac12\big\|(\N\otimes\id_R)(\psi)-\psi\big\|_1
 \ge 1-\varepsilon/2 .
\end{aligned}
 \label{eq:survival}
\end{equation}
The factor $1/2$ follows because the state difference is traceless.

The vectors $v(\rho)$ form a compact convex set. Let $v_*$ be its point of least Euclidean norm. Differentiating the squared norm along the segment from $v_*$ to $v(\rho)$ at its initial point gives $\operatorname{Re}\langle v_*,v(\rho)\rangle\ge\|v_*\|_2^2$. Set $c_\alpha=\overline{v_{*,\alpha}}/\|v_*\|_2$ and $K=\sum_\alpha c_\alpha K_\alpha$. Then $\Tr(\rho K)=\langle v_*,v(\rho)\rangle/\|v_*\|_2$, so~\eqref{eq:survival} gives, for every $\rho$,
\begin{equation}
 \operatorname{Re}\Tr(\rho K)\ge\|v_*\|_2\ge\sqrt{1-\varepsilon/2}.
 \label{eq:principal}
\end{equation}
For each unit vector $u$, $\|Ku\|\ge|\langle u,Ku\rangle|$, whence $K^\dagger K\ge(1-\varepsilon/2)I$.

Complete the unit row $(c_\alpha)_\alpha$ to a unitary on $E$. The first Kraus operator in the resulting representation is $K$. This only rotates the complementary output and leaves~\eqref{eq:eta} unchanged.

Write $K=UP$ in polar form. Since $K$ is square and invertible, $U$ is unitary. Postcompose $\N$ with $X\mapsto U^\dagger XU$ to obtain $\N'$ with principal Kraus operator $P$. This preserves the complementary output and can be absorbed into the degrading map, so $\eta(\N')=\eta(\N)$. Collect the remaining operators of $\N'$ in $B=\sum_{i=1}^r\ket i\otimes B_i$. Trace preservation gives $P^2+B^\dagger B=I$ and hence
\begin{equation}
 x:=\|B\|^2=\|I-P^2\|\le\varepsilon/2\le1/8 .
 \label{eq:gauge}
\end{equation}
If $x=0$, then $\N'=\id$ and the environment output is constant, so $\eta(\N)=0$. Otherwise, $P=(I-B^\dagger B)^{1/2}\ge\sqrt{7/8}\,I\ge(7/8)I$. Factoring $I-P^2$ gives $\|I-P\|\le (8/15)x\le(9/16)x$.

The CP part $X\mapsto\sum_i B_iXB_i^\dagger$ has diamond norm $\|B^\dagger B\|=x$. Since $PXP-X=(P-I)XP+X(P-I)$ and $\|P\|\le1$, the principal part differs from the identity by at most $2\|I-P\|$ in diamond norm. Thus
\begin{equation}
 \delta:=\dn{\N'-\id}\le 2\|I-P\|+x\le (17/8)x .
 \label{eq:delta}
\end{equation}

\subsection{A first-order correction of the Kraus operators}
\label{sec:cancel}
Set $L=(\N')^\dagger-\id$, so $\|L\|_{\cb}=\delta$. Embedding a column $S$ in a square block matrix with all other columns zero preserves its norm. Thus $\|L(S)\|\le\delta\|S\|$ regardless of the column length.

To undo $\id+L$ to first order, define
\begin{equation}
 T=(\id-L)B,\qquad Q=(I-T^\dagger T)^{1/2}.
 \label{eq:construction}
\end{equation}
Let $t=\|T\|$. Since $T-B=-L(B)$, we have $t\le(1+\delta)\sqrt{x}$, and Eqs.~\eqref{eq:gauge} and \eqref{eq:delta} give
\begin{equation}
 \|T-B\|\le(17/8)x^{3/2},\qquad
 t\le(81/64)\sqrt{x}.
 \label{eq:column}
\end{equation}

Since $t^2\le(81/64)^2/8<15/64$, we have $Q\ge(7/8)I$ and $\|I-Q\|\le(8/15)t^2\le(7/8)x$. As $Q^2+T^\dagger T=I$, the operators $(Q,T_1,\ldots,T_r)$ define a channel. We take its complement as the degrading map $\D$ for $\N'$.

Set $Y=B^\dagger B-T^\dagger T=Q^2-P^2$. Solving $Q(Q-P)+(Q-P)P=Y$ gives $Q-P=\int_0^\infty e^{-uQ}Ye^{-uP}\,du$. Since $P,Q\ge(7/8)I$,
\begin{equation}
 \|Q-P\|\le\frac{(t+\sqrt{x})\|T-B\|}{7/4}\le 3x^2 .
 \label{eq:roots}
\end{equation}

Let $\Delta=\D\circ\N'-(\N')^c$. By~\eqref{eq:complement}, its $i0$ entry is $X\mapsto\Tr(C_iX)$ with $C_i=(\N')^\dagger(QT_i)-PB_i$. Using $(\id+L)T=B-L^2B$ yields
\begin{equation}
\begin{aligned}
 C={}&(\id+L)(QT)-PB \\
   ={}&-L^2B+(Q-P)T+(P-I)(T-B) \\
      &+L\bigl((Q-I)T\bigr).
\end{aligned}
 \label{eq:cancel}
\end{equation}
The potentially dominant term $L(B)=O(x^{3/2})$ has canceled. The four remaining terms have norms at most $\delta^2\sqrt{x}$, $3x^2t$, $(9/16)x\|T-B\|$, and $(7/8)\delta xt$, respectively. Equations~\eqref{eq:delta} and~\eqref{eq:column} give
\begin{equation}
 \|C\|\le 13x^{5/2}.
 \label{eq:offdiag}
\end{equation}

\subsection{Diamond norm of the reconstruction error}
\label{sec:blocks}
Decompose $E=\mathbb C\ket0\oplus E_1$, with blocks $00$, $01$, $10$, and $11$. Fix a reference $R$ and an arbitrary operator $X$ on $A\otimes R$.

\emph{Off-diagonal blocks.} The $10$ block maps $R$ to $E_1\otimes R$ and satisfies
\begin{align}
 [(\Delta\otimes\id_R)(X)]_{10}
 &=\Tr_A[(C\otimes I_R)X],\label{eq:rectidentity}\\
 \tn{[(\Delta\otimes\id_R)(X)]_{10}}
 &\le \|C\|\,\tn{X}.\label{eq:rect}
\end{align}
The rectangular partial trace acts entrywise on the column. Its adjoint sends $Z$ to $I_A\otimes Z$ up to permutations of tensor factors, preserving the operator norm. Trace-norm duality thus gives~\eqref{eq:rect} for all $R$. Taking the adjoint of the $10$ block evaluated at $X^\dagger$ gives the same bound for the $01$ block.

\emph{Diagonal blocks.} For an operator column $S$, write $F_S(X)=\Tr_A(SXS^\dagger)$. Suppressing reference identities, we have
\begin{equation}
 TXT^\dagger-BXB^\dagger=(T-B)XT^\dagger+BX(T-B)^\dagger.\label{eq:productdiff}
\end{equation}
Taking trace norms after the partial trace gives
$\dn{F_T-F_B}\le(t+\sqrt{x})\|T-B\|.$
Since $\dn{F_B}=x$, the noise block already has size $O(x)$ before composition. The additional error from applying $F_B$ to the receiver's output is thus at most $x\delta$. Indeed, $\Delta_{11}=(F_T-F_B)\circ\N'+F_B\circ(\N'-\id)$, so
\begin{equation}
 \dn{\Delta_{11}}\le(t+\sqrt{x})\|T-B\|+x\delta\le7x^2 ,
 \label{eq:noisy}
\end{equation}
since $(1+81/64)(17/8)+17/8<7$. Both channels in $\Delta$ preserve trace. Thus $\Delta_{00}=-\Tr_{E_1}\circ\Delta_{11}$ and the same bound holds for the $00$ block.

\emph{Combining the blocks.} Embedding any one block in the full output preserves its trace norm. The triangle inequality, \eqref{eq:offdiag}, \eqref{eq:rect}, \eqref{eq:noisy}, and $x\le1/8$ give
\begin{align}
 \eta(\N)&\le\dn{\Delta}\le14x^2+26x^{5/2}\le24x^2\le6\varepsilon^2 .
 \label{eq:sum}
\end{align}
The final step uses $x\le\varepsilon/2$ from~\eqref{eq:gauge}. For the original channel, the receiver first undoes $U$, then applies $\D$ and rotates the environment back to the original basis.

\emph{Remaining range.} Since the input and output systems coincide, we may take $\D=\N^c$ for the original channel. Then
\begin{equation}
 \eta(\N)\le\dn{\N^c\circ(\id-\N)}\le\varepsilon .
 \label{eq:linear}
\end{equation}
For $\varepsilon\ge1/6$ this is at most $6\varepsilon^2$. Together with~\eqref{eq:sum} for $\varepsilon\le1/4$, this proves Theorem~\ref{thm:universal}.\hfill\IEEEQED

\emph{Can the exponent be increased?} Let $\mathfrak C_d$ be the set of channels on $\mathbb C^d$, and write $\varepsilon(\N)=\dn{\N-\id}$. For a class $\mathfrak C$ of such channels, define
\begin{equation}
 \alpha^*(\mathfrak C)=\sup\left\{\alpha>0\ \middle|\
 \sup_{\substack{\N\in\mathfrak C\\0<\varepsilon(\N)\le1}}
 \frac{\eta(\N)}{\varepsilon(\N)^\alpha}<\infty\right\}.\label{eq:exponent}
\end{equation}
Since $\eta\le2$, replacing the cutoff $1$ by any fixed positive cutoff leaves the exponent unchanged. Set
\begin{equation}
 \alpha_d^*=\alpha^*(\mathfrak C_d),\quad
 \alpha_{\mathrm{univ}}^*=\alpha^*\!\left(\bigcup_{d\ge2}\mathfrak C_d\right).\label{eq:classes}
\end{equation}
For $\alpha_d^*$ the constant in the bound may depend on $d$, whereas $\alpha_{\mathrm{univ}}^*$ requires a single constant valid in all dimensions. Theorem~\ref{thm:universal} and the inclusion of the classes give
\begin{equation}
 2\le\alpha_{\mathrm{univ}}^*\le\alpha_d^*,\qquad d\ge2.\label{eq:compare}
\end{equation}
Could either inequality be strict? Both are equalities for every $d\ge2$.
Theorem~\ref{thm:coef} gives a lower bound that holds for every degrading map.
For mixtures of the identity with a reset channel in dimension $d$, this bound and Theorem~\ref{thm:universal} give $\eta=\Theta(\varepsilon^2)$, so $\alpha_d^*\le2$. The lower bound quantifies how far the unique linear map that reconstructs the environment exactly falls short of complete positivity.

Moreover, for mixtures of the identity with any fixed channel, the correction~\eqref{eq:construction} attains the optimal quadratic coefficient when applied directly to the Kraus representation obtained from the mixture.

At exponent $2$, we also ask for the smallest constant valid for the full range $0<\varepsilon\le2$. Write
\begin{equation}
 C^*=\sup_{d\ge2}\ \sup_{\substack{\N\in\mathfrak C_d\\\N\ne\id}}
 \frac{\eta(\N)}{\varepsilon(\N)^2}.\label{eq:global}
\end{equation}

\section{Sharpness of the quadratic exponent}
\label{sec:coef}
Fix a noise channel $\Phi$ with Kraus operators $A_1,\ldots,A_r$. For $\N_p=(1-p)\id+p\Phi$, we have $\varepsilon(\N_p)=p\dn{\Phi-\id}$ for $0\le p\le1$. Constants in $O_\Phi(\cdot)$ may depend on $\Phi$, the dimension, and the Kraus representation.

The mixture directly yields the Kraus representation
\begin{equation}
 P=\sqrt{1-p}\,I,\quad B_i=\sqrt p\,A_i,\quad 1\le i\le r.\label{eq:natural}
\end{equation}
We call this the \emph{natural mixture representation} and use it to define $\N_p^c$. The principal Kraus operator $P$ is already positive semidefinite and proportional to the identity, so the selection procedure in Sec.~\ref{sec:gauge} is unnecessary.

For $0\le p\le1/8$, applying the first-order correction~\eqref{eq:construction} directly to this representation gives $T_i=\sqrt p\,(2A_i-\N_p^\dagger(A_i))$ and $Q=(I-\sum_i T_i^\dagger T_i)^{1/2}$. Let $\D_p^{\rm corr}$ be the complement associated with $(Q,T_1,\ldots,T_r)$ and write
\begin{equation}
 e_{\rm corr}(p)=\dn{\D_p^{\rm corr}\circ\N_p-\N_p^c}.\label{eq:correrror}
\end{equation}

\begin{mainresult}
\begin{theorem}\ifQADlinks\phantomsection\fi\label{thm:coef}
Fix a channel $\Phi(X)=\sum_{i=1}^r A_i X A_i^\dagger$ on $A\simeq\mathbb C^d$ and let $\N_p=(1-p)\id+p\Phi$. With $[X,Y]=XY-YX$, define
\begin{equation}
 M=\sum_{i,k=1}^r[A_i,A_k]^\dagger[A_i,A_k].
 \label{eq:M}
\end{equation}
The optimal and corrected reconstruction errors satisfy
\begin{equation}
 \lim_{p\downarrow0}\frac{\eta(\N_p)}{p^2}
 =\lim_{p\downarrow0}\frac{e_{\rm corr}(p)}{p^2}=2\|M\|.
 \label{eq:sharp}
\end{equation}
\end{theorem}
\end{mainresult}

\emph{Remark (Independence of the Kraus representation).}
The operator $M$ in~\eqref{eq:M} depends only on $\Phi$. Any Kraus family for $\Phi$ is obtained from a minimal one by an isometry $u$. By bilinearity, the column of ordered commutators transforms by $u\otimes u$, also an isometry. Its Gram operator $M$ is therefore unchanged.

\emph{When does the coefficient vanish?} By~\eqref{eq:M}, $M=0$ exactly when the $A_i$ commute pairwise. Then all Kraus operators $K_i$ of the natural mixture representation commute, so $\N_p^\dagger(K_i^\dagger K_j)=K_i^\dagger(\sum_k K_k^\dagger K_k)K_j=K_i^\dagger K_j$. Thus $\N_p^c\circ\N_p=\N_p^c$ for every $p\in[0,1]$~\cite{KFG}. Otherwise~\eqref{eq:sharp} gives $\eta(\N_p)=\Theta(p^2)$ as $p\downarrow0$.

\emph{Sharpness from~\eqref{eq:sharp}.} Fix $d\ge2$. For the reset channel $\Phi_d(X)=\Tr(X)\ket0\bra0$, index the Kraus operators as $A_i=\ket0\bra{i-1}$ for $1\le i\le d$. Then
\begin{align}
 [A_i,A_k]&=\delta_{i1}A_k-\delta_{k1}A_i,\label{eq:resetcomm}\\
 M&=2\sum_{i=2}^{d}A_i^\dagger A_i=2(I-\ket0\bra0).\label{eq:resetM}
\end{align}
Thus $\|M\|=2$. The input $\ket1$ distinguishes $\Phi_d$ perfectly from the identity, so $\varepsilon=\varepsilon(\N_p)=2p$. Equation~\eqref{eq:sharp} yields
\begin{equation}
 \eta(\N_p)=4p^2+o(p^2)=\varepsilon^2+o(\varepsilon^2).\label{eq:reseterror}
\end{equation}
For every $\alpha>2$, the ratio $\eta(\N_p)/\varepsilon^\alpha$ diverges as $p\downarrow0$ in this fixed dimension. Together with Theorem~\ref{thm:universal}, this gives
\begin{equation}
 \boxed{\alpha_{\mathrm{univ}}^*=\alpha_d^*=2\qquad(d\ge2).}\label{eq:expsharp}
\end{equation}
No uniformity of the remainder in $d$ is needed.

\emph{The universal constant.} The reset example and Theorem~\ref{thm:universal} give $1\le C^*\le6$. Section~\ref{sec:example} raises the lower bound to $2$.

\subsection{The obstruction to complete positivity}
\label{sec:schur}
For $0\le p<1/2$, $\dn{\N_p-\id}\le 2p<1$, so $\N_p$ is invertible by a Neumann series. Set
\begin{align}
 \Rmap_p&=\N_p^c\circ\N_p^{-1},\label{eq:reconstructor}\\
 \Sp&=(\N_p^\dagger)^{-1}
       =\id+p(\id-\Phi^\dagger)+O_\Phi(p^2).\label{eq:inverse}
\end{align}
The trace- and Hermiticity-preserving map $\Rmap_p$ is the unique linear solution of $\Rmap_p\circ\N_p=\N_p^c$~\cite{WPG,CRS,Bradler}. Let $d_p$ be its diamond distance to the CPTP maps $A\to E$. For any such $\D$, $\N_p^c-\D\circ\N_p=(\Rmap_p-\D)\circ\N_p$. Since $\dn{\N_p}=1$ and $\dn{\N_p^{-1}}\le(1-2p)^{-1}$,
\begin{equation}
 (1-2p)d_p\le\eta(\N_p)\le d_p .
 \label{eq:sandwich}
\end{equation}

Let $2s=\dn{\Rmap_p}-1$. By~\cite[Thm.~3]{RTG}, $\Rmap_p=(1+s)\D_+-s\D_-$ for channels $\D_\pm$. Choosing $\D_+$ gives $d_p\le2s$. The reverse triangle inequality gives $d_p\ge2s$, so \mbox{$d_p=\dn{\Rmap_p}-1$}.

For a linear map $\Lambda:A\to E$ we use the \emph{full transpose} of its unnormalized Choi matrix in fixed bases, output first,
\begin{equation}
 \W(\Lambda)=
 \left(\sum_{a,b}\Lambda(\ket{a}\bra{b})\otimes\ket{a}\bra{b}\right)^{\mathsf T}.
 \label{eq:choi}
\end{equation}
By Choi's criterion~\cite{Choi}, $\W(\Lambda)\ge0$ iff $\Lambda$ is CP. For Hermiticity-preserving $\Lambda$ the $ij$ block is $\Lambda^\dagger(\ket i\bra j)$, so $\Tr_E\W(\Lambda)=\Lambda^\dagger(I_E)$. In particular, by~\eqref{eq:complement}, $W=\W(\Rmap_p)$ has blocks $W_{ij}=\Sp(K_i^\dagger K_j)$ for $K_0=\sqrt{1-p}\,I$ and $K_i=\sqrt p\,A_i$, $i\ge1$. Since $\Sp(I)=I$,
\begin{align}
 W_{00}&=(1-p)I,\qquad
 W_{0j}=\sqrt{p(1-p)}\,\Sp(A_j),\label{eq:Whead}\\
 W_{ij}&=p\,\Sp(A_i^\dagger A_j),\qquad i,j\ge1 .\label{eq:Wblocks}
\end{align}

Let $H_p$ be the Schur complement of $W_{00}$ in $W$. Then
\begin{align}
 (H_p)_{ij}
 &=p\left[\Sp(A_i^\dagger A_j)-\Sp(A_i)^\dagger\Sp(A_j)\right],\label{eq:schurentry}\\
 H_p&=-p^2G+O_\Phi(p^3),\label{eq:schur}\\
 G_{ij}&=\sum_k[A_i,A_k]^\dagger[A_j,A_k].\label{eq:G}
\end{align}
Equation~\eqref{eq:schurentry} is exact. To obtain~\eqref{eq:schur}, expand the commutators using $\sum_k A_k^\dagger A_k=I$ to get
\begin{equation}
\begin{aligned}
 G_{ij}={}&\Phi^\dagger(A_i^\dagger A_j)-\Phi^\dagger(A_i^\dagger)A_j\\
 &-A_i^\dagger\Phi^\dagger(A_j)+A_i^\dagger A_j .
\end{aligned}
 \label{eq:Gexpanded}
\end{equation}
Substitution of~\eqref{eq:inverse} gives $-G_{ij}$ as the coefficient of $p^2$ in $(H_p)_{ij}$. The remainder in~\eqref{eq:schur} is in operator norm. As a Gram matrix, $G$ is positive semidefinite, with $\Tr_{E_1}G=M$. If $G\ne0$, the negative term in~\eqref{eq:schur} precludes complete positivity for all sufficiently small $p>0$.

\subsection{Lower bound for every degrading map}
\label{sec:lower}
Fix a full-rank state $\rho$ on a reference copy of $A$. Put $Z_\rho(\Lambda)=(I_E\otimes\sqrt\rho)\,\W(\Lambda)\,(I_E\otimes\sqrt\rho)$. Both $Z=Z_\rho(\Rmap_p)$ and $Z_\rho(\D)$ have trace one for every CPTP map $\D$, and $Z_\rho(\D)\ge0$. Moreover,
\begin{equation}
 \dn{\Rmap_p-\D}\ge\tn{Z_\rho(\Rmap_p)-Z_\rho(\D)} .
 \label{eq:filter}
\end{equation}
Indeed, for $\ket{\Omega}=\sum_a\ket{a}\otimes\ket{a}$ the vector $\ket{\psi_\rho}=(I\otimes(\sqrt\rho)^{\mathsf T})\ket{\Omega}$ has norm one. Applying $\Lambda\otimes\id$ to $\ket{\psi_\rho}\bra{\psi_\rho}$ gives $Z_\rho(\Lambda)^{\mathsf T}$, and full transposition preserves trace norm.

Write $Z=\left(\begin{smallmatrix}a&b\\ b^\dagger&c\end{smallmatrix}\right)$ relative to $E=\mathbb C\ket0\oplus E_1$, where $a=(1-p)\rho$ and $b=O_\rho(\sqrt p)$. Constants in $O_\rho$ may also depend on $\rho$. Since $\rho$ is invertible, the Schur complement of $a$ in $Z$ is
\begin{equation}
 h=(I_{E_1}\otimes\sqrt\rho)H_p(I_{E_1}\otimes\sqrt\rho).\label{eq:filteredH}
\end{equation}
To test the negative part, set $V_\rho=\binom{-a^{-1}b}{I}$ and let $\Pi_\rho=V_\rho(V_\rho^\dagger V_\rho)^{-1}V_\rho^\dagger$ project orthogonally onto its range. We have $V_\rho^\dagger Z V_\rho=h$ and $V_\rho^\dagger V_\rho=I+b^\dagger a^{-2}b=I+O_\rho(p)$. By~\eqref{eq:schur},
\begin{equation}
\begin{aligned}
 \Tr(\Pi_\rho Z)
 &=\Tr[(V_\rho^\dagger V_\rho)^{-1}h]\\
 &=-p^2\Tr(\rho M)+O_\rho(p^3).
\end{aligned}
 \label{eq:witness}
\end{equation}

For traceless Hermitian $Y$ and any projection $\Pi$, $\|Y\|_1\ge2\Tr(\Pi Y)$ by the positive-part decomposition. Take $Y=Z_\rho(\D)-Z$ and $\Pi=\Pi_\rho$. Since $\Tr[\Pi_\rho Z_\rho(\D)]\ge0$, \eqref{eq:filter} and~\eqref{eq:witness} yield
\begin{equation}
 \dn{\Rmap_p-\D}\ge 2p^2\Tr(\rho M)-O_\rho(p^3).
 \label{eq:lowerD}
\end{equation}
The remainder is independent of $\D$. Taking the infimum over all CPTP $\D$ and then the lower limit as $p\downarrow0$ at fixed $\rho$ gives $\liminf_{p\downarrow0}d_p/p^2\ge2\Tr(\rho M)$. Only now do we take the supremum over full-rank states, which can approximate a pure state in the top eigenspace of $M$. By~\eqref{eq:sandwich},
\begin{equation}
 \liminf_{p\downarrow0}\eta(\N_p)/p^2\ge 2\|M\|.
 \label{eq:lower}
\end{equation}

\subsection{The Kraus correction attains the coefficient}
\label{sec:upper}
Apply~\eqref{eq:construction} directly to the natural mixture representation. Here $P=\sqrt{1-p}\,I$, $x=p$, and $L=p\mathcal L$ with $\mathcal L=\Phi^\dagger-\id$. Thus
\begin{equation}
 T_i=\sqrt p\,\bigl(A_i-p\mathcal L(A_i)\bigr),\qquad
 Q=(I-T^\dagger T)^{1/2}.
 \label{eq:mix}
\end{equation}
For $0\le p\le1/8$, we have $P\ge(7/8)I$, $\|I-P\|=p/(1+\sqrt{1-p})\le(8/15)p$, and $\delta=\|L\|_{\cb}\le2p$. These bounds suffice for~\eqref{eq:column}--\eqref{eq:noisy} with $x=p$. In particular, $Q\ge(7/8)I$, so $(Q,T)$ defines a channel. Summing the block estimates gives $e_{\rm corr}(p)\le14p^2+26p^{5/2}\le24p^2$, without using $x\le\varepsilon/2$.

Set $\Delta_p=\D_p^{\rm corr}\circ\N_p-\N_p^c$. By~\eqref{eq:offdiag} and~\eqref{eq:rect}, its off-diagonal blocks have diamond norm at most $13p^{5/2}$ each.

For $i,j\ge1$, expanding~\eqref{eq:mix} in the noise block gives
\begin{equation}
\begin{aligned}
 {}[\W(\Delta_p)]_{ij}
 &=\N_p^\dagger(T_i^\dagger T_j)-p A_i^\dagger A_j\\
 &=p^2\bigl[\mathcal L(A_i^\dagger A_j)-\mathcal L(A_i)^\dagger A_j\\
 &\hspace{2.5em}{}-A_i^\dagger\mathcal L(A_j)\bigr]+O_\Phi(p^3)\\
 &=p^2G_{ij}+O_\Phi(p^3).
\end{aligned}
 \label{eq:match}
\end{equation}
The same $G$ that enters~\eqref{eq:schur} with a minus sign appears here with a plus sign. Trace preservation fixes the $00$ block as the negative sum of the diagonal noise blocks. Thus
\begin{equation}
 \W(\Delta_p)=p^2\bigl((-M)\oplus G\bigr)+O_\Phi(p^{5/2}).
 \label{eq:leading}
\end{equation}
For a Hermiticity-preserving map $\Lambda:A\to E$, the positive and negative parts of $\W(\Lambda)$ correspond to CP maps whose diamond norms are bounded by the respective traces. Hence
\begin{equation}
 \dn{\Lambda}\le\tn{\W(\Lambda)}\le d_A d_E\|\W(\Lambda)\|.\label{eq:choiestimate}
\end{equation}
With $d_E=r+1$ fixed, the remainder in~\eqref{eq:leading} is therefore $O_\Phi(p^{5/2})$ in diamond norm. The leading map has two orthogonal output blocks. One is $X\mapsto-\Tr(MX)$. The other is CP with adjoint mapping $I$ to $\Tr_{E_1}G=M$. Both have diamond norm $\|M\|$, attained simultaneously on any top eigenstate of $M$. The trace norms add, giving
\begin{equation}
 e_{\rm corr}(p)=2p^2\|M\|+O_\Phi(p^{5/2}).\label{eq:attainment}
\end{equation}
Combining $\eta(\N_p)\le e_{\rm corr}(p)$ with~\eqref{eq:lower} proves~\eqref{eq:sharp}.\hfill\IEEEQED

For $M\ne0$, the ratio $e_{\rm corr}(p)/\eta(\N_p)$ tends to one. For $M=0$, commutativity gives $\Phi^\dagger(A_i)=A_i$. Thus~\eqref{eq:mix} leaves the Kraus operators unchanged and $e_{\rm corr}(p)=\eta(\N_p)=0$ on $[0,1/8]$.

\subsection{Parameter shifts and examples}
\label{sec:example}
If $\Phi^\dagger(A_i)=(1-\gamma_i)A_i$, then~\eqref{eq:mix} rescales each $A_i$ by $\sqrt p\,(1+\gamma_i p)$. For qubit Pauli noise with $A_i=\sqrt{c_i}\,\sigma_i$, $c_i\ge0$ and $\sum_{i=1}^3c_i=1$, anticommutation gives $\gamma_i=2\sum_{k\ne i}c_k$. The corrected probabilities are
\begin{equation}
 c_ip(1+\gamma_i p)^2
 =c_i\Big(p+4p^2\sum_{k\ne i}c_k\Big)+O(p^3).\label{eq:pauliweights}
\end{equation}
This recovers the shifts of~\cite[extended version, Thm.~15]{LLS} through second order for fixed Pauli mixtures. Equation~\eqref{eq:construction} also applies when the $A_i$ are not eigenoperators.

\emph{A common shift.} Suppose $\Phi^\dagger(A_i)=(1-\gamma)A_i$ for all $i$ and some real $\gamma$, as in~\cite{LLH}. Summing the diagonal blocks in~\eqref{eq:Gexpanded} gives $M=I-2(1-\gamma)I+I=2\gamma I$. Hence $\eta(\N_p)=4\gamma p^2+o(p^2)$. By~\eqref{eq:mix}, $T_i=\sqrt p\,(1+\gamma p)A_i$, so the corrected map is $\N_s^c$ with $s=p(1+\gamma p)^2$. The shift $s_0=p+2\gamma p^2$ of~\cite{LLH} attains the same coefficient. Indeed, $s-s_0=O(p^3)$ implies $|\sqrt s-\sqrt{s_0}|=O(p^{5/2})$. The Stinespring isometries then differ by $O(p^{5/2})$ in operator norm, giving $\dn{\N_s^c-\N_{s_0}^c}=O(p^{5/2})$ as in~\eqref{eq:noisy}.

\emph{Qubit depolarizing noise.} With total Pauli error probability $p$ and Pauli matrices $\sigma_i$, write
\begin{equation}
 \Dep_p(X)=(1-p)X+\frac p3\sum_{i=1}^3\sigma_i X\sigma_i .\label{eq:depolarizing}
\end{equation}
Here $A_i=\sigma_i/\sqrt3$, so $\Phi^\dagger(\sigma_i)=-\sigma_i/3$ and $\gamma=4/3$. For sufficiently small $p>0$, the first equality below follows from either~\cite[Cor.~1.3]{MF} or~\cite[Thm.~1]{BLL}, and the second follows from~\eqref{eq:sharp}.
\begin{align}
 Q(\Dep_p)-Q^{(1)}(\Dep_p)&=0,\label{eq:capacityeq}\\
 \eta(\Dep_p)&=\tfrac{16}{3}p^2+o(p^2)>0 .\label{eq:deperror}
\end{align}
Leditzky, Leung, and Smith~\cite{LLS} bounded the regularization gain via approximate degradability. Here the gain vanishes while the optimal error remains positive. For $0<p<1$, $\Dep_p$ has Choi rank four, exceeding the bound of two for degradable channels with qubit output~\cite{CRS}. Theorem~\ref{thm:coef} quantifies this obstruction to leading order.

For the shift $s_0=p+(8/3)p^2$, Ref.~\cite[extended version, Thm.~13]{LLS} gives an upper bound with coefficient $\tfrac89(6+\sqrt2)$. Our calculation shows that this map attains the optimal $16/3$.

Each Pauli error on half a Bell pair takes it to an orthogonal state. The trace norm change $2p$ saturates $p\dn{\Phi-\id}\le2p$, so $\varepsilon(\Dep_p)=2p$ and $\eta(\Dep_p)/\varepsilon(\Dep_p)^2\to4/3$.

\emph{Anticommuting unitaries.} On $m\ge1$ qubits, take $n=2m+1$ Hermitian unitaries $g_i$ given by the Pauli strings
\begin{equation}
 Z^{\otimes(j-1)}\otimes S\otimes I^{\otimes(m-j)}
 \;(S=X,Y),\; Z^{\otimes m},\label{eq:generators}
\end{equation}
where $1\le j\le m$. Any two distinct strings anticommute at exactly one site. Let $\Psi_n$ have Kraus operators $A_i=g_i/\sqrt n$ and set $\mathcal A_{p,n}=(1-p)\id+p\Psi_n$. Since $g_kg_i g_k=-g_i$ for $k\ne i$, $\Psi_n^\dagger(g_i)=(2/n-1)g_i$ and $M=4(1-1/n)I$.

Since $\Tr g_i=0$, acting on half of a maximally entangled state gives an orthogonal state. Thus $\varepsilon(\mathcal A_{p,n})=2p$.

For each fixed $n$, \eqref{eq:sharp} gives
\begin{equation}
 \lim_{p\downarrow0}
 \frac{\eta(\mathcal A_{p,n})}{\varepsilon(\mathcal A_{p,n})^2}
 =2\left(1-\frac1n\right).\label{eq:anticomm}
\end{equation}
Each limit is at most $C^*$. Taking $n\to\infty$ requires no uniform remainder. Together with Theorem~\ref{thm:universal}, this gives
\begin{equation}
 \boxed{2\le C^*\le6.}\label{eq:globalbounds}
\end{equation}
The exact value of $C^*$ remains open.

\section{Conclusion}
\label{sec:conclusion}
As a finite-dimensional channel approaches the identity, its optimal environment reconstruction error vanishes at least quadratically in its diamond distance $\varepsilon=\dn{\N-\id_A}$ to the identity. The bound $\eta(\N)\le6\varepsilon^2$ is independent of both the system dimension and the Kraus rank. A reset channel in each dimension $d\ge2$ shows that no larger exponent is possible, even if the constant is allowed to depend on $d$.

For mixtures of the identity with a fixed channel $\Phi$, the commutators of the noise Kraus operators determine the optimal quadratic coefficient $2\|M\|$. If these operators commute pairwise, exact reconstruction is possible for every mixing probability. Otherwise, there is a constant $c_\Phi>0$ such that every degrading map incurs an error of at least $c_\Phi p^2$ for all sufficiently small $p>0$. The first-order correction used to prove Theorem~\ref{thm:universal} attains the optimal coefficient when applied directly to the Kraus representation obtained from the mixture. For qubit depolarizing noise, the coefficient is strictly positive, even though regularization yields no gain in quantum capacity at sufficiently low noise.

The quadratic bound extends to channels with small recovery error and limits the gain from regularizing private information (Appendix~\ref{sec:imp}). Further refinements of these bounds may clarify how the structure of quantum noise affects the accuracy of channel simulation and the rates attainable in quantum communication.

\appendices
\section{Recovery and private capacity}
\label{sec:imp}
\subsection{Approximately correctable channels}
For a finite-dimensional channel $\N:A\to B$, take $\D:B\to E$ in~\eqref{eq:eta} and define the recovery error
\begin{equation}
 \xi=\min_{\Rmap:B\to A\ {\rm CPTP}}
 \dn{\Rmap\circ\N-\id_A}.
 \label{eq:xi}
\end{equation}
Fix a decoder $\Rmap$ and set $\mathcal M=\Rmap\circ\N$. As in~\cite[extended version, Sec.~5]{LLS}, compose the Stinespring isometries and trace out the decoder environment $F$ to obtain $\Tr_F\circ\mathcal M^c=\N^c$. For any channel $\D':A\to E\otimes F$ for $\mathcal M$, take $\D=\Tr_F\circ\D'\circ\Rmap$. Contractivity and Theorem~\ref{thm:universal} give
\begin{align}
 \N^c-\D\circ\N
 &=\Tr_F\circ(\mathcal M^c-\D'\circ\mathcal M),\label{eq:traceF}\\
 \eta(\N)&\le\eta(\mathcal M)
 \le 6\dn{\Rmap\circ\N-\id_A}^2 .\label{eq:decode}
\end{align}
Minimizing over decoders gives $\xi$ as in~\eqref{eq:xi}. In the notation of Mao and Fang~\cite[Eq.~(1)]{MF}, $r_{\rm rec}(\N)=\xi/2$. Thus
\begin{equation}
 \eta(\N)\le6\xi^2=24r_{\rm rec}(\N)^2 .
 \label{eq:rec}
\end{equation}
For $A=B$, the identity decoder gives $\xi\le\varepsilon$.

\subsection{How much can regularization add?}
For input dimension $d\ge2$ and any finite output dimension, either $r_{\rm rec}(\N)\le10^{-5}/d$~\cite[Thm.~1.1]{MF} or $Q^{(1)}\ge\log_2 d-1/(12d^2)$~\cite[Thm.~2]{BLL} suffices for $Q=Q^{(1)}$. Yet for qubit depolarizing noise, $P>P^{(1)}$ for all sufficiently small $p>0$~\cite[Prop.~4]{BLL}.

Here $P^{(1)}$ maximizes $I(X\!:\!B)-I(X\!:\!E)$ over input ensembles with classical label $X$. Its regularization is the private capacity $P$. If the minimal environment dimension is $r=1$, $\N$ is isometric and all four quantities equal $\log_2 d$. Assume $r\ge2$ and $a=6\xi^2\le1$. With binary entropy $h_2$ in bits, set
\begin{align}
 f_r(a)&=\tfrac a2\log_2(r-1)+h_2(a/2),\label{eq:fr}\\
 g_r(a)&=a\log_2 r+(1+a/2)h_2\big(a/(2+a)\big).\label{eq:gr}
\end{align}
By~\eqref{eq:rec}, $\N$ is $a$-degradable. Hence~\cite[preprint, Thm.~3.4(iii)--(iv)]{SSWR} gives
\begin{align}
 0\le P-P^{(1)}&\le f_r(a)+3g_r(a),\label{eq:pgain}\\
 0\le P-Q^{(1)}&\le 2f_r(a)+4g_r(a).\label{eq:ptotal}
\end{align}
The second bound adds $P^{(1)}-Q^{(1)}\le f_r(a)+g_r(a)$ to the first. Both $f_r$ and $g_r$ equal $\tfrac a2\log_2(1/a)+O_r(a)$ as $a\downarrow0$. Thus for fixed $r$,
\begin{align}
 P-P^{(1)}&\le 24\xi^2\log_2(1/\xi)+O_r(\xi^2),\label{eq:privategain}\\
 P-Q^{(1)}&\le 36\xi^2\log_2(1/\xi)+O_r(\xi^2).\label{eq:privategap}
\end{align}
The first bound limits the gain from regularizing private information. When $Q=Q^{(1)}$, the second bounds the gap~$P-Q$.

\section*{Acknowledgment}
\noindent ChatGPT (OpenAI, 6.3 Astra) assisted with mathematical arguments and proof drafts. Claude (Anthropic, Fable 5.2) helped check some of the arguments and verify them with numerical explorations. Both systems assisted with the organization of the paper and language polishing. All mathematical derivations, reported results, scientific interpretations, and conclusions were independently verified and approved by the authors.

\IEEEtriggeratref{3}


\begin{thebibliography}{14}

\bibitem{BLL}
S. Bhalerao, L. Lami, F. Leditzky, D. Leung, F. A. Mele, G. Smith, and M. Tomamichel, ``Single-letter quantum capacity of low-noise channels,'' \paperarxiv{2612.22841v1}, 2026.
\bibitem{DS}
I. Devetak and P. W. Shor, ``The capacity of a quantum channel for simultaneous transmission of classical and quantum information,'' \emph{Commun. Math. Phys.}, vol.~256, no.~2, pp.~287--303, 2005, \paperdoi{10.1007/s00220-005-1317-6}.
\bibitem{SSWR}
D. Sutter, V. B. Scholz, A. Winter, and R. Renner, ``Approximate degradable quantum channels,'' \emph{IEEE Trans. Inf. Theory}, vol.~63, no.~12, pp.~7832--7844, Dec. 2017, \paperdoi{10.1109/TIT.2017.2754268}. Preprint: \paperarxiv{1412.0980v3}.
\bibitem{LLS}
F. Leditzky, D. Leung, and G. Smith, ``Quantum and private capacities of low-noise channels,'' \emph{Phys. Rev. Lett.}, vol.~120, no.~16, Art.~no.~160503, Apr. 2018, \paperdoi{10.1103/PhysRevLett.120.160503}. Extended version, \paperarxiv{1705.04335v3}.
\bibitem{LLH}
Y.-F. Lo, Y.-C. Lee, and M.-H. Hsieh, ``Symmetry-enforced quadratic approximate-degradability bounds for noisy Landau--Streater channels,'' accepted for publication in \emph{Physical Review A}, Dec.~7, 2026, \paperdoi{10.1103/ptjz-snbv}.
\bibitem{MF}
H. Mao and K. Fang, ``Quantum capacity of all low-noise channels: exact solution and high orders,'' \paperarxiv{2612.20522v2}, 2026.
\bibitem{FC}
C.-H. F. Fung and H. F. Chau, ``Relation between physical time-energy cost of a quantum process and its information fidelity,'' \emph{Phys. Rev. A}, vol.~90, no.~2, Art.~no.~022333, Aug. 2014, \paperdoi{10.1103/PhysRevA.90.022333}. \paperarxiv{1404.3309v2}.
\bibitem{KSW}
D. Kretschmann, D. Schlingemann, and R. F. Werner, ``The information-disturbance tradeoff and the continuity of Stinespring's representation,'' \emph{IEEE Trans. Inf. Theory}, vol.~54, no.~4, pp.~1708--1717, Apr. 2008, \paperdoi{10.1109/TIT.2008.917696}.
\bibitem{KFG}
F. Kianvash, M. Fanizza, and V. Giovannetti, ``Bounding the quantum capacity with flagged extensions,'' \emph{Quantum}, vol.~6, Art.~no.~647, Feb. 2022, \paperdoi{10.22331/q-2022-02-09-647}.
\bibitem{WPG}
M. M. Wolf and D. P\'erez-Garc\'ia, ``Quantum capacities of channels with small environment,'' \emph{Phys. Rev. A}, vol.~75, no.~1, Art.~no.~012303, Jan. 2007, \paperdoi{10.1103/PhysRevA.75.012303}.
\bibitem{CRS}
T. S. Cubitt, M. B. Ruskai, and G. Smith, ``The structure of degradable quantum channels,'' \emph{J. Math. Phys.}, vol.~49, no.~10, Art.~no.~102104, Oct. 2008, \paperdoi{10.1063/1.2953685}.
\bibitem{Bradler}
K. Br\'adler, ``The pitfalls of deciding whether a quantum channel is (conjugate) degradable and how to avoid them,'' \emph{Open Syst. Inf. Dyn.}, vol.~22, Art.~no.~1550026, 2015, \paperdoi{10.1142/S1230161215500262}.
\bibitem{RTG}
B. Regula, R. Takagi, and M. Gu, ``Operational applications of the diamond norm and related measures in quantifying the non-physicality of quantum maps,'' \emph{Quantum}, vol.~5, Art.~no.~522, Aug. 2021, \paperdoi{10.22331/q-2021-08-09-522}.
\bibitem{Choi}
M.-D. Choi, ``Completely positive linear maps on complex matrices,'' \emph{Linear Algebra Appl.}, vol.~10, no.~3, pp.~285--290, 1975, \paperdoi{10.1016/0024-3795(75)90075-0}.
\end{thebibliography}
\end{document}